\documentclass[11pt]{article}

\usepackage[T1]{fontenc}
\usepackage{amsmath,amssymb,amsthm}
\usepackage[margin=1.15in]{geometry}
\usepackage{booktabs}
\usepackage[colorlinks=true,linkcolor=blue,citecolor=blue,urlcolor=blue]{hyperref}

\theoremstyle{plain}
\newtheorem{theorem}{Theorem}
\newtheorem{lemma}[theorem]{Lemma}
\newtheorem{corollary}[theorem]{Corollary}
\newtheorem{proposition}[theorem]{Proposition}
\theoremstyle{definition}
\newtheorem*{definition}{Definition}

\newcommand{\LPT}{\mathrm{LPT}}
\newcommand{\BF}{\mathrm{BF}}
\newcommand{\R}{\mathbb{R}}
\newcommand{\one}{\mathbf{1}}
\newcommand{\lag}[1]{\preceq_{#1}}
\newcommand{\mass}[1]{\mu_{#1}}

\title{Balancing a decreasing sequence\\under a round-robin constraint}
\author{Burak Arslan\\\small Independent researcher, Ankara, Turkey\\\small \texttt{burak4arslan@gmail.com}}
\date{29 December 2026}

\begin{document}
\maketitle

\begin{abstract}
Items of non-increasing value are handed out one at a time to $n$ players.
Graham's LPT rule gives each item to the player whose total is smallest. Under
a \emph{round-robin constraint} --- the items are cut into consecutive blocks
of $n$ and each player takes exactly one item of each block --- the
corresponding greedy rule gives each item to the player whose total is
smallest among those still waiting in the block. In scheduling this is the LD
rule of Coffman and Sethi, also called RLPT, and it is known that its largest
total is never below LPT's and its smallest never above. We prove the whole
comparison: after every item, for every number of players, LPT's vector of
totals is majorized by the constrained rule's. The proof takes less than two
pages. Majorization is not carried from one block to the next; a stronger
relation is, which records that whatever has to come down lies at least one item above
what has to go up. The constrained
rule is in fact the worst of a whole class: every rule that never passes over
a player who is both poorer and holds no more items is majorized by it, LPT
with a quota per player included. We find the largest possible cost of the
constraint, and an explicit bound for the range of the constrained rule's
totals in terms of the spreads and gaps of the blocks. We also settle a conjecture
of Diaz on that range: as stated it is false for every $n$, even for convex
profiles, and it is true when the differences of consecutive values decay no
faster than a power. An order inside the blocks that is chosen with foresight
can beat LPT, but only by a factor of at most $(5n-2)/(4n-1)$ for the largest
total and $(5n-3)/(4n-2)$ for the smallest, and both are sharp. This includes a
shorter proof of a conjecture of Coffman and Sethi, first proved by Ravi and
Tun\c{c}el. All theorems are machine-checked in Lean 4.
\end{abstract}

\section{Introduction}

Items of value $v_0, v_1, v_2, \dots \ge 0$ are handed out one at a time to
$n$ players. A player's \emph{total} is the sum of the items the player holds.
We compare two rules.
\begin{itemize}
\item \textbf{LPT} \cite{graham1969}: each item goes to a player whose total
  is smallest at that moment.
\item \textbf{BF}, \emph{behind first}: the items are cut into consecutive
  \emph{blocks} of $n$, and each item goes to a player whose total is smallest
  among those who have not yet had an item of its block.
\end{itemize}
So BF is LPT under a round-robin constraint: everybody gets exactly one item
of every block. If $y_1 \le \dots \le y_n$ are the totals at the start of a
block, BF gives the $i$-th item of the block to the player with total $y_i$.
Ties may be broken in any way. Players with equal totals are interchangeable,
so the multiset of totals does not depend on the choice.

For $x, y \in \R^n$ with the same sum write $x \prec y$, \emph{$x$ is
majorized by $y$}, if for every $k$ the $k$ smallest entries of $x$ add up to
at least as much as the $k$ smallest entries of $y$. Equivalently
$\sum_i \varphi(x_i) \le \sum_i \varphi(y_i)$ for every convex $\varphi$
\cite{moa}: $x$ is the more balanced of the two in every such sense at once.

\begin{theorem}\label{thm:main}
Suppose that no item is larger than an item of an earlier block. Then after
every item the vector of LPT's totals is majorized by the vector of BF's
totals.
\end{theorem}

The hypothesis holds for every non-increasing sequence, which is the case of
interest; inside a block the order is free. So the constraint never helps,
whatever one asks of the totals: the largest, the smallest, the range, the
variance, the sum of the $k$ largest, any sum of convex costs. For the largest
and the smallest total this was known (\S\ref{sec:related}).

The second theorem puts the first in its place. Call it \emph{justified} to
give the next item to a player $p$ if every player whose total is smaller than
$p$'s holds more items than $p$. LPT's choices are justified, because nobody's
total is smaller. BF's are justified, because BF serves a player who holds the
fewest items, and among those players one whose total is smallest.

\begin{theorem}\label{thm:class}
Let the sequence be non-increasing, and let every item be given to a player to
whom it is justified to give it at that moment. Then after every item the
vector of totals is majorized by the vector of BF's totals.
\end{theorem}

Round-robin is thus the worst among all rules that never pass over a player
who is behind on both counts. The class is large: it contains, for example,
LPT with a quota --- nobody may take more than $c$ items, or more than $c$ out
of every $cn$ consecutive ones --- and the rule that minimises the total plus
a fixed cost per item (\S\ref{sec:class}).

Theorem \ref{thm:main} is proved in \S\ref{sec:proof}. Section \ref{sec:cost} finds how large the difference
between the two vectors can be. Sections \ref{sec:range} and \ref{sec:diaz}
are about BF alone: how large its range is at the end, and what this says
about a conjecture of Diaz \cite{diaz2026}.

Theorem \ref{thm:main} is about the greedy way of meeting the constraint.
Somebody who knows the whole sequence can choose the order inside the blocks so
that LPT is beaten. Section \ref{sec:orders} shows how much can be gained in
this way: the largest total can be lowered by a factor of at most
$(5n-2)/(4n-1)$ and the smallest raised by a factor of at most
$(5n-3)/(4n-2)$, and both are best possible.

All theorems of this paper, with its proposition and its corollaries, are
machine-checked in Lean 4, from the rules as defined above and with nothing
assumed (\S\ref{sec:checks}).

\section{Related work}\label{sec:related}

\paragraph{Scheduling.} Read the items as jobs, the players as identical
machines and the totals as completion times. Sort the jobs by non-increasing
length and cut them into \emph{ranks} of $n$. The round-robin constraint is
the \emph{rank restriction}: every machine processes one job of each rank.
These are the schedules that minimise total flow time, in the description of
Conway, Maxwell and Miller that \cite{ravi2013} recalls, and BF is the
\emph{LD} algorithm that Coffman and Sethi \cite{coffmansethi1976} proposed
for choosing among them. Walter \cite{walter2013} calls it \emph{RLPT},
restricted LPT. That paper records that Coffman and Sethi proved that the makespan of
the LPT schedule is no worse than that of the RLPT schedule, and proves that
LPT's smallest completion time is at least RLPT's (Theorem 2.1 of
\cite{walter2013}); the comparison of ranges follows (Corollary 2.2 there).
These are the two extreme cases of Theorem \ref{thm:main}, and for $n \le 3$
they are all of it. We have not been able to consult \cite{coffmansethi1976}
itself and rely on \cite{walter2013} and \cite{ravi2013} for what it contains.
How far LD's makespan can be from the best schedule under the rank restriction
is the subject of a conjecture of Coffman and Sethi, proved in \cite{ravi2013}
and \cite{ravi2015}. Section \ref{sec:orders} has a shorter proof, and the
counterpart for the smallest completion time. We have found no comparison of the two
rules in the majorization order.

A bound on the number of jobs per machine is the constraint of the
cardinality constrained makespan problem \cite{dellamico2001}. LPT among the
machines that still have room is a rule that Theorem \ref{thm:class} covers.

\paragraph{Balls into bins.} Majorization is the standard way to compare
allocation processes when all balls weigh the same. It is known that the order
is not preserved when they do not; Talwar and Wieder \cite{talwarwieder2007},
who credit this to Berenbrink, Friedetzky, Hu and Martin, name it as the
reason why the known techniques do not reduce the weighted case to the
unweighted one. The same thing happens here, with two players and one block
(\S\ref{sec:remarks}). The relation of \S\ref{sec:proof} is what we use in its
place; it needs the weights to decrease from block to block.

\paragraph{Fair division and turn orders.} The orders in which everybody
picks once in every block are the \emph{recursively balanced} picking
sequences. Celine, Suksompong and Yuen \cite{celine2025} show that they all
carry the same egalitarian price relative to other picking sequences, and
characterise their approximate maximin-share guarantees; Amanatidis, Aziz,
Birmpas, Fusco, Leonardi and Reiffenh\"auser \cite{amanatidis2026} study pure
Nash equilibria of round-robin and of the fixed recursively balanced
sequences. There the players value the items differently. Here all players
value them alike, and the comparison is with assignments that need not come
from such a sequence. The name \emph{behind first} is that of Diaz
\cite{diaz2026}, who studies the rule as an adaptive turn order; for penalty
shootouts between two teams it was proposed by Anbarci, Sun and \"Unver
\cite{anbarci2021}.

\section{Proof of Theorem \ref{thm:main}}\label{sec:proof}

\subsection{A relation that remembers a distance}

For $z \in \R^n$ let $N_z(s) = \#\{i : z_i \le s\}$. Intervals are half-open,
$[a,b) = \{s : a \le s < b\}$, and empty when $a \ge b$; $\one[a,b)$ is the
indicator function. For a non-negative step function $h$ of bounded support
let
\[
  \mass{c}(h) = \int_{-\infty}^{c} h(s)\, ds ,
\]
the \emph{mass of $h$ below $c$}. It grows with $h$ and with $c$. Moving an
interval up by $w$ moves its mass up by $w$, so
\begin{equation}\label{eq:shift}
  \mass{c}(\one[a+w,b+w)) \;=\; \mass{c-w}(\one[a,b)) .
\end{equation}

\begin{definition}
Let $x, y \in \R^n$ have the same sum and let $l \ge 0$. We write
$x \lag{l} y$ if
\[
  \mass{c}\bigl((N_x - N_y)^+\bigr) \;\le\;
  \mass{c-l}\bigl((N_y - N_x)^+\bigr)
  \qquad \text{for every } c \in \R .
\]
\end{definition}

To turn $y$ into $x$, some totals must rise, through the levels where
$N_y > N_x$, and others must fall, through the levels where $N_x > N_y$. The
relation says that the falling can be matched with the rising in such a way
that whatever falls lies at least $l$ above what it is matched with.

\begin{lemma}\label{lem:rel}
Let $x, y, z \in \R^n$ have the same sum and let $l \ge 0$.
\begin{enumerate}
\item[(a)] If $N_y - N_x = f - g$ with step functions $f, g \ge 0$, and
  $\mass{c}(g) \le \mass{c-l}(f)$ for every $c$, then $x \lag{l} y$.
\item[(b)] If $x \lag{l} y$ and $y \lag{l} z$, then $x \lag{l} z$.
\item[(c)] $x \lag{l} x$; and if $x \lag{l} y$ and $0 \le l' \le l$, then
  $x \lag{l'} y$.
\item[(d)] If $x \lag{l} y$, then $x \prec y$.
\end{enumerate}
\end{lemma}

\begin{proof}
(a) Let $m = \min(f, g)$. Then $(N_y - N_x)^+ = f - m$ and
$(N_x - N_y)^+ = g - m$, and
$\mass{c}(g) - \mass{c}(m) \le \mass{c-l}(f) - \mass{c-l}(m)$ because
$\mass{c}(m) \ge \mass{c-l}(m)$.
(b) Add the two inequalities and use (a) with
$f = (N_z - N_y)^+ + (N_y - N_x)^+$ and
$g = (N_y - N_z)^+ + (N_x - N_y)^+$.
(c) The mass below $c$ grows with $c$.
(d) By (c) we may take $l = 0$. Then $\int_{-\infty}^{c} N_x \le
\int_{-\infty}^{c} N_y$, that is
$\sum_i (c - x_i)^+ \le \sum_i (c - y_i)^+$, for every $c$. Let $c$ be the
$k$-th smallest entry of $y$. The right side is $kc$ minus the sum of the $k$
smallest entries of $y$, and the left side is at least $kc$ minus the sum of
the $k$ smallest entries of $x$.
\end{proof}

\subsection{One block}

For totals $x \in \R^n$ and a block $w = (w_1, \dots, w_n)$ of items
$w_i \ge 0$, in the order in which they are handed out, let $\LPT(x; w)$ and
$\BF(x; w)$ be the totals after the block. When a total grows from $t$ to
$t + w$, the function $N$ loses $\one[t, t+w)$.

\begin{lemma}[two rules, the same start]\label{lem:same-start}
If $v \le w_i$ for every $i$, then $\LPT(x; w) \lag{v} \BF(x; w)$.
\end{lemma}

\begin{proof}
Let $x_1 \le \dots \le x_n$. BF adds $w_i$ to the total $x_i$. Let
$\lambda_i$ be the total to which LPT adds $w_i$. Before that, at most $i-1$
players have had an item of the block, so one of the players $1, \dots, i$
still has the total they started with; hence $\lambda_i \le x_i$. Therefore
\[
  N_{\BF(x;w)} - N_{\LPT(x;w)}
  = \sum_i \bigl( \one[\lambda_i, \lambda_i + w_i) - \one[x_i, x_i + w_i)
    \bigr) = f - g,
\]
\[
  f = \sum_i \one[\lambda_i, x_i), \qquad
  g = \sum_i \one[\lambda_i + w_i,\, x_i + w_i) .
\]
Each interval of $g$ is one of $f$ moved up by $w_i \ge v$, so
$\mass{c}(g) \le \mass{c-v}(f)$ by \eqref{eq:shift}, and Lemma
\ref{lem:rel}(a) applies.
\end{proof}

\begin{lemma}[the same rule, two starts]\label{lem:same-rule}
If $x \lag{l} y$ and $v \le w_i \le l$ for every $i$, then
$\BF(x; w) \lag{v} \BF(y; w)$.
\end{lemma}

\begin{proof}
Let $x_1 \le \dots \le x_n$ and $y_1 \le \dots \le y_n$. At a level $s$ there
cannot be both an $i$ with $y_i \le s < x_i$ and one with $x_i \le s < y_i$:
the former are the $i$ with $N_x(s) < i \le N_y(s)$, the latter those with
$N_y(s) < i \le N_x(s)$. So $(N_y - N_x)^+ = \sum_i \one[y_i, x_i)$ and
$(N_x - N_y)^+ = \sum_i \one[x_i, y_i)$. After the block the totals are
$x_i + w_i$ and $y_i + w_i$, and
\[
  N_{\BF(y;w)} - N_{\BF(x;w)} = f - g, \qquad
  f = \sum_i \one[y_i + w_i, x_i + w_i), \quad
  g = \sum_i \one[x_i + w_i, y_i + w_i) .
\]
By \eqref{eq:shift}, and since $v \le w_i \le l$,
\[
  \mass{c}(g) \le \mass{c-v}\bigl((N_x - N_y)^+\bigr)
  \le \mass{c-v-l}\bigl((N_y - N_x)^+\bigr) \le \mass{c-v}(f) .
  \qedhere
\]
\end{proof}

\subsection{The induction}

\begin{proof}[Proof of Theorem \ref{thm:main}]
Let $X$ and $Y$ be the totals of LPT and BF at the start of a block. We show
that $X \lag{l} Y$, where $l$ is the largest item of the block. At the first
block $X = Y$. If the statement holds at a block $w$ with smallest item $v$,
then
\[
  \LPT(X; w) \;\lag{v}\; \BF(X; w) \;\lag{v}\; \BF(Y; w)
\]
by Lemmas \ref{lem:same-start} and \ref{lem:same-rule}, so
$\LPT(X; w) \lag{v} \BF(Y; w)$ by Lemma \ref{lem:rel}(b). No item of the next
block is larger than $v$, so by Lemma \ref{lem:rel}(c) the statement holds at
the next block.

By Lemma \ref{lem:rel}(d) this proves the theorem at the end of every block.
For a number of items that ends inside a block, replace the rest of that block
by zeros. The hypothesis still holds, and an item of value zero changes no
total.
\end{proof}

\subsection{Two remarks}\label{sec:remarks}

\paragraph{Majorization alone is not carried.} Take $n = 2$, $x = (1,1)$,
$y = (0,2)$ and the block $(2,0)$. Then $x \prec y$, but both rules turn $x$
into $(3,1)$ while BF turns $y$ into $(2,2)$. Here $x \lag{1} y$ and not
$x \lag{2} y$: what has to fall lies $1$ above what has to rise, and the item
is larger than that. In a run this cannot happen, because the distance after
a block is at least the smallest item handed out so far.

\paragraph{The order matters.} For $n = 2$ and the items $3, 1, 1, 1, 3$ LPT
ends with the totals $6, 3$ and BF with $5, 4$. So the hypothesis of Theorem
\ref{thm:main} cannot simply be dropped.

\section{Every justified rule}\label{sec:class}

\subsection{The class}

Let $X_i$ be the total of player $i$ and $k_i$ the number of items $i$ holds.
Giving the next item to $p$ is justified if $X_p \le X_i$ for every $i$ with
$k_i \le k_p$. Equivalently, there is a number $\kappa$ such that $p$ has the
smallest total among the players who hold at most $\kappa$ items. The
threshold $\kappa$ may change from item to item in any way at all:
\begin{itemize}
\item $\kappa = \min_i k_i$ is BF, and $\kappa = \infty$ is LPT;
\item $\kappa = c - 1$ is LPT when nobody may hold more than $c$ items, and
  $\kappa = cj - 1$ during the $j$-th run of $cn$ consecutive items is LPT
  when everybody takes $c$ items out of each such run;
\item if $p$ minimises $\varphi(X_i, k_i)$, where $\varphi$ is strictly
  increasing in the total and non-decreasing in the number of items, then the
  choice is justified. An example is $X_i + b k_i$ with $b \ge 0$: LPT when
  every item carries a fixed cost $b$ that is not counted in the totals.
\end{itemize}

\subsection{Proof of Theorem \ref{thm:class}}

Let F, \emph{fewest first}, be the rule that serves a player who holds the
fewest items, and among those one whose total is smallest. Started with
nothing handed out, F is BF.

\begin{lemma}\label{lem:swap}
Let totals $X_i$ and numbers $k_i$ be given, let
$u_1 \ge u_2 \ge \dots \ge u_M \ge 0$ be the items to come, and let $p$ be a
player to whom it is justified to give $u_1$. Let $Y$ be the final totals if
all these items are handed out by F, and $Z$ the final totals if $u_1$ goes to
$p$ and the others are handed out by F. Then $Z \prec Y$.
\end{lemma}

Theorem \ref{thm:class} follows. Let $H_j$ be the final totals when the first
$j$ items are given as in the theorem and the others by F. The lemma, applied
to the state after $j$ items, gives $H_{j+1} \prec H_j$. So the final totals
of the rule are majorized by $H_0$, which are BF's. The same holds after any
number of items, because the sequence may be cut there.

\begin{proof}[Proof of Lemma \ref{lem:swap}]
Let $m = \min_i k_i$ and $q = k_p$. If $q = m$, then F itself may give $u_1$
to $p$, and $Z$ and $Y$ agree up to order. So let $m < q$. Append as many
zeros to the items as are needed to complete the stages described next; this
changes no total.

\emph{Stages.} For $r \ge m$ let $L_r$ be the set of players with
$k_i \le r$, let $t_r$ be their number, and $T_r = t_m + \dots + t_r$, with
$T_{m-1} = 0$. The rule F works in stages $r = m, m+1, \dots$: when stage $r$
starts, the players in $L_r$ hold $r$ items each and all others hold more; in
the stage each player in $L_r$ gets one item, the $i$-th item of the stage
going to the $i$-th smallest total. In the run that leads to $Y$, stage $r$
uses the items $u_{T_{r-1}+1}, \dots, u_{T_r}$. The run that leads to $Z$
first gives $u_1$ to $p$. As $p \notin L_r$ for $r < q$, it then goes through
the stages $m, \dots, q-1$ with the same sets, but one item late: stage $r$
uses $u_{T_{r-1}+2}, \dots, u_{T_r+1}$. In stage $q$ it serves only the
players of $L_q$ other than $p$, who holds $q + 1$ items already. That takes
one item less, so from stage $q + 1$ on both runs serve the same sets with the
same items.

\emph{Before stage $q$.} Put $a = X_p$. The choice of $p$ is justified, so the
players in $L_q$ start with totals at least $a$ and always have totals at
least $a$. Let $h_r(s)$ be the number of players in $L_r$ whose total at the
end of stage $r$ is at most $s$ in the run to $Z$, minus the same number in
the run to $Y$. We claim that for $m - 1 \le r < q$
\begin{equation}\label{eq:star}
  h_r \ge 0 \quad\text{and}\quad
  \mass{c}(h_r) \le \mass{c}\bigl( \one[a + u_{T_r + 1},\, a + u_1) \bigr)
  \quad\text{for every } c .
\end{equation}
For $r = m - 1$ both sides are zero, as $L_{m-1}$ is empty. Let
$m \le r < q$ and let \eqref{eq:star} hold for $r - 1$. The players in $L_r$
who are not in $L_{r-1}$ have had nothing so far in either run, so at the
start of stage $r$ the difference for $L_r$ is still $h_{r-1}$. Let
$z_1 \le \dots \le z_t$ and $y_1 \le \dots \le y_t$, with $t = t_r$, be the
totals of $L_r$ at that moment in the two runs. Since $h_{r-1} \ge 0$, we have
$z_i \le y_i$ for every $i$ and $h_{r-1} = \sum_i \one[z_i, y_i)$. With
$T = T_{r-1}$ the stage adds $u_{T+i+1}$ to $z_i$ and $u_{T+i}$ to $y_i$, so
\[
  h_r = \sum_{i=1}^{t} \one[z_i + u_{T+i+1},\, y_i + u_{T+i})
  = \sum_{i=1}^{t} \one[z_i + u_{T+i+1},\, y_i + u_{T+i+1})
  + \sum_{i=1}^{t} \one[y_i + u_{T+i+1},\, y_i + u_{T+i}) .
\]
The first sum is $h_{r-1}$ with its intervals moved up. Its mass below $c$ is
at most $\mass{c}(h_{r-1}) \le \mass{c}(\one[a + u_{T+1}, a + u_1))$. In the
second sum $y_i \ge a$, so its mass below $c$ is at most that of
$\sum_i \one[a + u_{T+i+1}, a + u_{T+i}) = \one[a + u_{T_r+1}, a + u_{T+1})$.
Together this is \eqref{eq:star} for $r$.

\emph{Stage $q$.} Let $T = T_{q-1}$ and let $l = u_{T_q}$ be the last item of
the stage. In the run to $Y$ the total of $p$ is still $a$, which is smallest
in $L_q$, so $p$ gets $u_{T+1}$. The other players of $L_q$ get, in both runs
and in the order of their totals, the items $b_i = u_{T+1+i}$. As before, the
difference for these players at the start of the stage is
$h_{q-1} = \sum_i \one[z_i, y_i)$. At the end of the stage $p$ has
$a + u_{T+1}$ in the run to $Y$ and $a + u_1$ in the run to $Z$, and the
players outside $L_q$ have the same totals in both. So, for all players
together, the function $N$ of the run to $Y$ minus that of the run to $Z$ is
\[
  f - g, \qquad f = \one[a + u_{T+1},\, a + u_1), \quad
  g = \sum_i \one[z_i + b_i,\, y_i + b_i) .
\]
Since $b_i \ge l$, we get
$\mass{c}(g) \le \mass{c-l}(h_{q-1}) \le \mass{c-l}(f)$ from \eqref{eq:shift}
and \eqref{eq:star}. By Lemma \ref{lem:rel}(a) the totals of the run to $Z$
are in the relation $\lag{l}$ to those of the run to $Y$.

\emph{After stage $q$.} In each later stage both runs serve the same set $L_r$
with the same items, all at most $l$, and outside $L_r$ the totals agree. The
relation depends only on the difference of the two functions $N$, so it holds
between the totals on $L_r$, and Lemma \ref{lem:same-rule}, for $|L_r|$
players, carries it through the stage, with the last item of the stage as the
new $l$. At the end Lemma \ref{lem:rel}(d) gives $Z \prec Y$.
\end{proof}

\subsection{What the theorem does not say}

The following examples were found by computer search and are easily checked
by hand.

\paragraph{The rules in between are not ordered.} Let $n = 2$ and let the
items be $16, 10, 5, 4, 3, 2$. LPT ends with $21, 19$. If everybody must take
two of the first four items, the totals end at $20, 20$. BF ends with
$22, 18$. So a constraint can help; the
round-robin constraint, met greedily, cannot.

\paragraph{There need not be a best rule.} Let $n = 3$ and let the items be
$17, 14, 6, 6, 6, 4, 4$. Justified choices lead to three outcomes:
$(18,18,21)$, which is LPT's, $(17,20,20)$, and $(16,20,21)$, which is BF's.
Neither of the first two is majorized by the other.

\paragraph{Both hypotheses are needed.} Suppose one asks only that $p$ be no
richer than any of the players who hold the fewest items. With $n = 3$ and the
items $3, 2, 1, 1, 1, 1, 1$ the totals can then end at $2, 4, 4$, while BF
ends with $3, 3, 4$. And the hypothesis of Theorem \ref{thm:main} is not
enough for Theorem \ref{thm:class}: with $n = 3$ and the blocks
$3, 7, 6 \mid 2, 2, 3 \mid 2, 2$, justified choices can lead to $7, 9, 11$,
while BF ends with $7, 10, 10$.

\section{What the constraint costs}\label{sec:cost}

Let $S_k(z)$ be the sum of the $k$ largest entries of $z$.

\begin{theorem}\label{thm:cost}
Let the sequence be non-increasing with first item $v$. After any number of
items let $y$ be BF's totals, and let $x$ be the totals of any assignment
whatsoever of the same items. Then for $1 \le k < n$
\[
  S_k(y) - S_k(x) \;\le\; \frac{k(n-k)}{n}\, v .
\]
The constant cannot be lowered, not even when $x$ are LPT's totals. At the end
of a block $v$ may be replaced by the largest spread --- largest item minus
smallest --- of a block so far.
\end{theorem}

\begin{proof}
Let $D$ be the range of $y$, its largest entry minus its smallest, and $s$ the
sum of the items. The range of BF after a block is at most the larger of the
range before the block and the spread of the block (\cite{diaz2026}, Lemma 11;
also Theorem \ref{thm:one-block}(a) below). So at the end of a block $D$ is at
most the largest spread so far; and after any item $D \le v$, as one sees by
completing the block with zeros. If $A$ is the mean of the $k$ largest entries
of $y$ and $B$ the mean of the others, then $A - B \le D$ and
$kA + (n-k)B = s$, so
\[
  S_k(y) = kA = \frac{ks}{n} + \frac{k(n-k)}{n}(A - B)
  \le \frac{ks}{n} + \frac{k(n-k)}{n} D ,
\]
while $S_k(x) \ge ks/n$ for every $x$ with sum $s$.

For the constant, take $k$ items $1$ followed by many items $\epsilon$, whole
blocks in all. BF gives $1$ to $k$ players and $\epsilon$ to the others in the
first block, and the same to everybody from then on, so
$S_k(y) = ks/n + (1 - \epsilon)k(n-k)/n$. LPT brings the others up, and once
they have caught up its range is at most $\epsilon$, so
$S_k(x) \le ks/n + \epsilon k(n-k)/n$.
\end{proof}

For $k = 1$ this bounds BF's largest total by $2 - 1/n$ times the largest
total of any other assignment, since the latter is at least $v$. By Theorem
\ref{thm:class} the same holds for every justified rule. The factor is the
familiar one of list scheduling \cite{graham1969}, and the example with
$k = 1$ and $\epsilon$-items of total $n - 1$ shows that BF attains it in the
limit.

\section{The range under the constraint}\label{sec:range}

From here on only BF is considered, $n \ge 2$, and the sequence is
non-increasing. Let $g_1 \le \dots \le g_n$ be the totals before a block and
$w_1 \ge \dots \ge w_n$ its items. Put
\[
  D = g_n - g_1, \qquad T = \max(g_n - g_2,\; g_{n-1} - g_1), \qquad
  \delta = w_1 - w_n, \qquad e = \min_{j<n} (w_j - w_{j+1}) .
\]
So $D$ is the range of the totals, $T$ what is left of it when the richest or
the poorest player is taken away, whichever leaves more ($T = 0$ if $n = 2$),
$\delta$ the spread of the block and $e$ its smallest gap. Primes denote the
values after the block.

\begin{theorem}\label{thm:one-block}
\begin{enumerate}
\item[(a)] $D' \le \max(D - e,\; \delta)$;
\item[(b)] $T' \le \max(T, \delta) - e$;
\item[(c)] $D' \le \max(\delta,\; T - e,\; D - \delta)$.
\end{enumerate}
\end{theorem}

\begin{proof}
Let $h_j = g_j + w_j$ and $j < k$. Then
$h_j - h_k \le w_j - w_k \le \delta$, and even $\le \delta - e$ unless
$(j,k) = (1,n)$, because then one of the gaps that add up to $\delta$ is
missing. In the other direction
$h_k - h_j = (g_k - g_j) - (w_j - w_k) \le (g_k - g_j) - e$, which is at most
$D - e$, and at most $T - e$ unless $(j,k) = (1,n)$. Finally
$h_n - h_1 = D - \delta$. This gives (a) and (c).

For (b) let $\theta = \max(T, \delta) - e \ge 0$. By what was just said, all
differences $h_i - h_j$ are at most $\theta$, except perhaps one of
$h_1 - h_n$ and $h_n - h_1$, of which only one can be positive. If
$T' > \theta$, then $n \ge 3$, and either the largest of the $h_j$ exceeds
both the smallest and the second smallest by more than $\theta$, or the
smallest lies that far below both the largest and the second largest. Either
way two differences are larger than $\theta$, a contradiction.
\end{proof}

Part (a) improves the inequality $D' \le \max(D, \delta)$ of \cite{diaz2026}
by the gap $e$; it was the subject of the companion note \cite{companion}.

\begin{theorem}\label{thm:run}
Let the blocks have spreads $\delta_1, \dots, \delta_R$ and smallest gaps
$e_1, \dots, e_R$. Started from equal totals, BF ends with range at most
\[
  \max_{1 \le s \le R} \Bigl[\, \delta_s - \min\Bigl( \sum_{r=s}^{R} e_r,\;
  \sum_{r=s+1}^{R} \delta_r \Bigr) \Bigr] .
\]
\end{theorem}

\begin{proof}
Let $D_r$ and $T_r$ be the values after block $r$, so $D_0 = T_0 = 0$. By
Theorem \ref{thm:one-block}(b) and induction,
$T_R \le \max_{s \le R} (\delta_s - \sum_{r=s}^{R} e_r)$ for $R \ge 1$. Call
the bound of the theorem $B_R$. Its term $s = R$ is $\delta_R$, and
$D_1 = \delta_1 = B_1$. Let $R \ge 2$. By Theorem \ref{thm:one-block}(c),
$D_R$ is at most the largest of $\delta_R$, $T_{R-1} - e_R$ and
$D_{R-1} - \delta_R$. The second is at most $B_R$ by the bound for $T_{R-1}$.
For the third, $D_{R-1} \le B_{R-1}$ by induction, and
\[
  \min\Bigl( \sum_{r=s}^{R-1} e_r,\, \sum_{r=s+1}^{R-1} \delta_r \Bigr)
  + \delta_R \;\ge\;
  \min\Bigl( \sum_{r=s}^{R} e_r,\, \sum_{r=s+1}^{R} \delta_r \Bigr)
\]
because $\delta_R \ge e_R$.
\end{proof}

\begin{corollary}\label{cor:one}
Let $\delta_r - \delta_{r+1} \le e_r$ for $1 \le r < R$, and if $n = 2$ let
also $\delta_r \le 2 \delta_{r+1}$. Then BF, started from equal totals, ends
with range at most $\delta_R$.
\end{corollary}

\begin{proof}
If $n \ge 3$, then $\delta_r - \delta_{r+1} \le e_r \le \delta_r / 2$, so
$\delta_r \le 2 \delta_{r+1}$ in every case. Let $s < R$. First,
$\delta_s - \delta_R = \sum_{r=s}^{R-1} (\delta_r - \delta_{r+1}) \le
\sum_{r=s}^{R} e_r$. Second,
$\delta_s - \delta_{s+1} \le \delta_{s+1}$, hence
$\delta_s - \delta_{s+1} - \delta_{s+2} \le \delta_{s+1} - \delta_{s+2} \le
\delta_{s+2}$, and so on down to
$\delta_s - \sum_{r=s+1}^{R} \delta_r \le \delta_R$. So every term of Theorem
\ref{thm:run} is at most $\delta_R$.
\end{proof}

The constant $1$ is best possible: with blocks of equal spread and equal gaps
the range alternates between $\delta$ and $0$. For $n = 2$ the corollary is
contained in Proposition 12 of \cite{diaz2026}. Theorem \ref{thm:run} can be
exact where the corollary does not apply. For $n = 2$ and the values
$(1 - k/M)^d$, $0 \le k < M$, it gives the bounds $\frac{4}{3}\,\delta_R$ for
$d = 2$ and $\frac{47}{7}\,\delta_R$ for $d = 3$, for every $R \ge 3$, and
both values are attained.

\section{A conjecture of Diaz}\label{sec:diaz}

Let $M = nR$, and let the values $v_0 > v_1 > \dots > v_{M-1} > 0$ have the
form
\begin{equation}\label{eq:form}
  v_k = a_M\, w(k) + f(k/M), \qquad f \in C^1[0,1], \quad f'' \in L^1(0,1),
\end{equation}
where $|w(k+1) - w(k)| \le C (k+1)^{\beta-1}$ and
$|w(k+2) - 2w(k+1) + w(k)| \le C (k+1)^{\beta-2}$ for some $\beta < 1$. The
last block has spread $\delta_R = v_{M-n} - v_{M-1}$. Conjecture 18 of
\cite{diaz2026} says that if $\beta \ge 0$, then for every $n \ge 2$ there is
a constant $K$ such that for all large $M$ BF ends with range at most
$K \delta_R$. It is proved there for convex profiles with $f' < 0$, for
strictly concave values, for the cosine profile, and for two players under a
condition on consecutive spreads. Three cases are listed as open: $n \ge 3$
with a singular part $w$; convex profiles with $f'(1) = 0$; and, the cosine
aside, profiles neither convex nor concave.

The hypothesis \eqref{eq:form} bounds the differences of consecutive values
from above. What decides the matter is a bound from below, on how fast they
may shrink.

\subsection{When it is true}

\begin{theorem}\label{thm:power}
Let $n \ge 2$, $0 < c \le 1$ and $p \ge 0$. There is a constant $K$, depending
only on $n$, $c$ and $p$, with the following property. Let $R \ge 1$,
$M = nR$, and let the differences $q_k = v_k - v_{k+1} \ge 0$ satisfy
\begin{equation}\label{eq:power}
  q_j \;\ge\; c\; \frac{k+1}{j+1}\,
  \Bigl( \frac{M-1-j}{M-1-k} \Bigr)^{p}\, q_k
  \qquad (0 \le k \le j \le M - 2) .
\end{equation}
Then BF, started from equal totals, ends with range at most
$K (v_{M-n} - v_{M-1})$.
\end{theorem}

\begin{proof}
By Theorem \ref{thm:one-block}(a) and induction the final range is at most
\begin{equation}\label{eq:unrolled}
  \max_{1 \le s \le R} \Bigl( \delta_s - \sum_{r=s+1}^{R} e_r \Bigr) .
\end{equation}
The term $s = R$ is $\delta_R$. Fix $s < R$. Let $q_k$ be the largest difference
inside block $s$, so $\delta_s \le (n-1) q_k$. Put $u = R - s + 1$ and
$h = \lfloor u/2 \rfloor \ge 1$. If $q_j$ is a difference inside a later block
$r$, then
\begin{equation}\label{eq:later}
  \frac{k+1}{j+1} \ge \frac{(s-1)n + 1}{rn} \ge \frac{s}{rn} \ge
  \frac{1}{(1+r-s)\,n}, \qquad
  \frac{M-1-j}{M-1-k} \ge \frac{(R-r)n + 1}{un} ,
\end{equation}
and for $r \le s + h$ the last fraction is at least
$\frac{u-h}{un} \ge \frac{1}{2n}$. With $\Lambda = n(n-1)(2n)^p / c$ this gives
\[
  \sum_{r=s+1}^{R} e_r \;\ge\; \frac{c}{n (2n)^p}
  \sum_{i=1}^{h} \frac{1}{1+i}\; q_k
  \;\ge\; \frac{1}{\Lambda}\, \ln \frac{h+2}{2}\; \delta_s .
\]
So the term $s$ of \eqref{eq:unrolled} is not positive if $h \ge 2e^{\Lambda}$.
If $h < 2e^{\Lambda}$, then $u \le 2h + 1 < 4e^{\Lambda} + 1$. In this case
take $j = M - n$, which is in block $R$. Both fractions in \eqref{eq:later} are
at least $1/(un)$ then, so
\[
  \delta_R \;\ge\; q_{M-n} \;\ge\; \frac{c}{(un)^{1+p}}\; q_k
  \;\ge\; \frac{c}{n-1}\, \bigl( (4e^{\Lambda} + 1)\, n \bigr)^{-1-p}\, \delta_s .
\]
Hence $K = \frac{n-1}{c} \bigl( (4e^{\Lambda} + 1)\, n \bigr)^{1+p}$ will do.
\end{proof}

\begin{corollary}\label{cor:profiles}
Let $f(x) = f(1) + \int_x^1 \gamma$, where
$C_1 x^a (1-x)^b \le \gamma(x) \le C_2 x^a (1-x)^b$ for $0 < x < 1$, with
$a, b > -1$ and $C_1, C_2 > 0$. Then for every $n \ge 2$ there is a constant
$K$ such that BF ends with range at most $K(v_{M-n} - v_{M-1})$ for the values
$v_k = f(k/M)$, for every $M = nR$. The same is true of the expected order
statistics of $M$ exponential variables, $v_k = \sum_{i=k+1}^{M} 1/i$.
\end{corollary}

\begin{proof}
Let $k \le M - 2$. On $[k/M, (k+1)/M]$ the function $(1-x)^b$ is within a
factor $2^{|b|}$ of $((M-1-k)/M)^b$, and the mean of $x^a$ there is within a
constant factor, depending on $a$, of $((k+1)/M)^a$. So
$q_k = \int_{k/M}^{(k+1)/M} \gamma$ is, up to constant factors,
$M^{-1} ((k+1)/M)^a ((M-1-k)/M)^b$. As $a \ge -1$ this gives \eqref{eq:power}
with $p = \max(b, 0)$ and some $c > 0$ that does not depend on $M$. For the
order statistics $q_k = 1/(k+1)$, and \eqref{eq:power} holds with $c = 1$ and
$p = 0$.
\end{proof}

The nine profiles on which the conjecture was tested in \cite{diaz2026} are
all covered: $1 - x$, $1 - x^2$, $\sqrt{1-x}$, $(1-x)^2$, $e^{-x}$,
$e^{-5x}$, $e^{-5\sqrt{x}}$ with $a = -\frac12$, the cosine
$(1 + \cos \pi x)/2$ with $a = b = 1$, and the exponential order statistics.
The corollary contains profiles from each of the three open cases; one of the
third kind is $1 - 3x^2 + 2x^3$, with $a = b = 1$.

When $f'$ does not vanish at all, the constant is $1$, and neither convexity
nor a second derivative is needed.

\begin{proposition}\label{prop:c1}
Let $f \in C^1[0,1]$ with $f' < 0$ on $[0,1]$, and let $n \ge 2$. For all
large $M = nR$, BF ends with range at most $v_{M-n} - v_{M-1}$ for the values
$v_k = f(k/M)$.
\end{proposition}

\begin{proof}
Let $\mu > 0$ be the minimum of $-f'$ and $\omega$ the modulus of continuity
of $f'$. Then $e_r \ge \mu/M$, and $\delta_r - \delta_{r+1}$ is a sum of $n-1$
terms $q_k - q_{k+n}$, each at most $\omega(n/M)/M$. For large $M$ we have
$(n-1)\, \omega(n/M) \le \mu$, so
$\delta_r - \delta_{r+1} \le \mu/M \le \min(e_r, \delta_{r+1})$, and Corollary
\ref{cor:one} applies.
\end{proof}

\subsection{When it is false}

\begin{theorem}\label{thm:false}
There is a convex function $f \in C^1[0,1]$ with $f'' \in L^1(0,1)$, positive
and strictly decreasing, such that for every $n \ge 2$ and the values
$v_k = f(k/M)$, $M = nR$, the final range of BF divided by
$v_{M-n} - v_{M-1}$ is unbounded as $R$ grows.
\end{theorem}

So the conjecture fails for every $n$, without a singular part, and for convex
profiles; by Proposition \ref{prop:c1} such a profile must have $f'(1) = 0$.
If the proof is started from a positive $\gamma_0$ that is not monotone and
equals $1 - x$ near $1$, it gives a profile that is neither convex nor concave.

\begin{proof}
For a continuous $\gamma \ge 0$ on $[0,1]$ let
$f_\gamma(x) = 1 + \int_x^1 \gamma$. The ranges of BF depend only on
differences of values within a block, so the range after $r$ blocks for the
values $f_\gamma(k/M)$ depends only on $\gamma$ on $[0, (rn-1)/M]$. We also
use that $D' \ge D - \delta$, as $h_n - h_1 = D - \delta$ in the proof of
Theorem \ref{thm:one-block}.

Let $n_1, n_2, \dots$ be a sequence in which every integer $\ge 2$ occurs
infinitely often. We construct functions $\gamma_0, \gamma_1, \dots$ and
numbers $M_i$ and $\kappa_i > 0$ such that
\[
  \gamma_i(x) = \kappa_i (1 - x) \qquad \text{for } x \ge 1 - 1/M_i ,
\]
starting with $\gamma_0(x) = 1 - x$ and $M_0 = \kappa_0 = 1$. Let $i \ge 1$ and
write $n$ for $n_i$. Let $M = M_i$ be a multiple of $n$ with
$M \ge (2n+1) M_{i-1}$; then $M \ge 3n$. Let $D^*$ be the range of BF before
the last two of the $M/n$ blocks, for the values $f_{\gamma_{i-1}}(k/M)$. For
$a \in \{n, 2n\}$ and $0 < \kappa_i \le \kappa_{i-1}$ let $\gamma_i$ be equal to
$\gamma_{i-1}$ up to $1 - (a+1)/M$, equal to $\kappa_i (1-x)$ from $1 - a/M$
on, and linear in between. Let $\eta$ be the integral of $\gamma_i$ over
$[1 - a/M,\, 1]$. It is as small as we like if $\kappa_i$ is small.

If $D^* > 0$, take $a = 2n$ and $\kappa_i$ so small that $(i+1)\eta \le D^*$.
The range before the last two blocks is still $D^*$, and the last two spreads
add up to at most $\eta$. So the final range is at least
$D^* - \eta \ge i\eta \ge i\,(v_{M-n} - v_{M-1})$.

If $D^* = 0$, take $a = n$. The range after the last block but one is then the
spread $\delta > 0$ of that block, and this does not depend on $\kappa_i$. Take
$\kappa_i$ so small that $(i+1)\eta \le \delta$. The last spread is at most
$\eta$, so the final range is at least
$\delta - \eta \ge i\eta \ge i\,(v_{M-n} - v_{M-1})$.

Since $1 - (a+1)/M_i \ge 1 - 1/M_{i-1}$, the function $\gamma_{i-1}$ is
$\kappa_{i-1}(1-x)$ where it is changed. So every $\gamma_i$ is decreasing,
$\gamma_i \le \gamma_{i-1}$, and all later functions agree with $\gamma_i$ on
$[0, 1 - 1/M_i]$. Hence $\gamma = \lim \gamma_i$ is positive and decreasing on
$[0,1)$, has finitely many linear pieces on $[0,y]$ for every $y < 1$, and is
at most $1 - x$. So $\gamma$ is continuous on $[0,1]$ with $\gamma(1) = 0$, and
$\gamma'$ is integrable. The function $f = f_\gamma$ has $f' = -\gamma$ and
$f'' = -\gamma' \ge 0$ and is as claimed. For $M = M_i$ and $n = n_i$ the
final range and the last spread are those computed with $\gamma_i$, so their
ratio is at least $i$, and every $n$ is $n_i$ for infinitely many $i$.
\end{proof}

The function of the proof is made for the purpose, but smooth profiles that
are flat enough seem to behave in the same way. For $f(x) = e^{-1/(1-x)}$, with
$f(1) = 0$, which is infinitely differentiable, the final range divided by
$v_{M-n} - v_{M-1}$ is
\begin{center}
\begin{tabular}{@{}lccccc@{}}
\toprule
$R$ & $10$ & $20$ & $40$ & $80$ & $160$ \\
\midrule
$n = 2$ & $10^{1.7}$ & $10^{5.3}$ & $10^{12.8}$ & $10^{30.2}$ & $10^{62.5}$ \\
$n = 3$ & $10^{1.8}$ & $10^{5.7}$ & $10^{12.7}$ & $10^{29.9}$ & $10^{62.7}$ \\
$n = 5$ & $10^{1.8}$ & $10^{5.7}$ & $10^{13.0}$ & $10^{29.1}$ & $10^{62.0}$ \\
\bottomrule
\end{tabular}
\end{center}
computed with $500$ digits.

\section{Other orders inside the blocks}\label{sec:orders}

The round-robin constraint leaves the order inside each block free, and BF is
only the greedy way of choosing it. Call an assignment \emph{round-robin} if
every player gets exactly one item of every block, or at most one if the block
is not finished. It may be made by any rule, and with full knowledge of the
items to come. The sequence is non-increasing in this section.

\paragraph{The same order in every block is the worst.} Let player $i$ get the
$i$-th item of every block. The $k$ largest totals of this assignment add up
to the $k$ largest items of every block taken together, and in no round-robin
assignment can $k$ players have more. So its totals majorize those of every
round-robin assignment after every item, BF's among them, and hence LPT's.

\paragraph{A clever order can beat LPT.} Let $n = 2$ and let the items be
$100, 97, 90, 89, 80, 79, 70, 67$. LPT and BF both end with $337, 335$. If the
players take their turns in the order $1\,2 \mid 2\,1 \mid 1\,2 \mid 2\,1$,
both end with $336$. So Theorem \ref{thm:main} does not extend to all
round-robin assignments. An order that wins in the end has been behind before:
at the first item after which the totals of a round-robin assignment are not
those of BF, they strictly majorize them, since from equal totals at the start
of a block BF makes the most balanced choice. To find an order for
which the largest total is as small as possible is NP-hard (Bruno, Coffman and
Sethi, see \cite{ravi2013}). But there is a limit to what can be gained.

\begin{theorem}\label{thm:orders}
After any number of items let $y$ be the totals of BF, or those of LPT, and
let $z$ be the totals of any round-robin assignment of the same items. Then
\[
  \max_i y_i \;\le\; \frac{5n-2}{4n-1}\, \max_i z_i
  \qquad\text{and}\qquad
  \min_i z_i \;\le\; \frac{5n-3}{4n-2}\, \min_i y_i .
\]
Neither constant can be lowered, for BF or for LPT.
\end{theorem}

For BF the first inequality is the conjecture that Coffman and Sethi made in
1976. Ravi, Tun\c{c}el and Huang \cite{ravi2013} proved it for $n \le 3$,
for at most three blocks and for more than five, and Ravi and Tun\c{c}el
\cite{ravi2015} in general, by a study of minimal counterexamples. The proof below is shorter and gives
both inequalities. We have not found the second one in the literature. Walter
\cite{walter2013} shows that BF's smallest total is at least $1/n$ of the
largest that is possible without the constraint.

\subsection{Taking away the poorest player}

A \emph{state} consists of $n$ totals and of the blocks still to come, with
$n$ items in each. In this subsection totals and items may be any real
numbers, and the blocks need not have anything to do with each other. BF gives
the $i$-th largest item of a block to the player with the $i$-th smallest
total. For a state $S$ let $M(S)$ be the largest total when BF has handed out
everything, and $\Sigma(S)$ the sum of all its totals and items. If $n \ge 2$,
let $S^-$ be what is left of $S$ when the poorest player is taken away, and
with this player the largest item of every block. Call $S$ \emph{tight} if
$n = 1$ or $M(S^-) < M(S)$.

\begin{lemma}\label{lem:tight}
Let $S$ be a state with $n$ players, let $z_1$ be its smallest total, let $h$
be the sum of the largest items of its blocks, and let $\Delta \ge 0$ be at
least the spread of each of its blocks.
\begin{enumerate}
\item[(a)] If $n \ge 2$, then
  $M(S^-) \le M(S) \le \max(M(S^-),\, z_1 + h)$.
\item[(b)] If $S$ is tight, then $n M(S) - \Sigma(S) \le (n-1)\Delta$.
\end{enumerate}
\end{lemma}

\begin{proof}
(a) Run BF from both states. After some of the blocks let
$u_1 \le \dots \le u_n$ be the totals from $S$, let
$v_1 \le \dots \le v_{n-1}$ be those from $S^-$, and let $g$ be $z_1$ plus the
largest items of these blocks. We show that
\[
  u_1 \le g \qquad\text{and}\qquad
  v_i \le u_{i+1} \le \max(v_i, g) \quad (1 \le i < n) .
\]
At the start $u_1 = g$ and $v_i = u_{i+1}$. A block
$b_1 \ge \dots \ge b_n$ adds $b_1$ to $u_1$ and to $g$, and $b_{i+1}$ to
$u_{i+1}$ and to $v_i$, so the inequalities hold for the new totals before
they are sorted again. They survive the sorting. On the left, the $i$-th
smallest of the new $v$'s is at most the $i$-th smallest of the new totals
other than $u_1 + b_1$, and this is at most the $(i+1)$-th smallest of all of
them. On the right, the list $u_1, \dots, u_n$ is entry by entry at most the
list $g, \max(v_1, g), \dots, \max(v_{n-1}, g)$. This is preserved when both
lists are sorted, and to sort the second one is to sort the $v$'s. After the last block, $i = n - 1$ gives (a).

(b) Write $M$ for $M(S)$. We use induction on the number of blocks to come. If
$n = 1$, both sides are $0$. If $n \ge 2$ and there is no block to come, $S$
is not tight. So let $n \ge 2$, let $b_1 \ge \dots \ge b_n$ be the next block,
and let $S'$ be the state after it, with totals $a_1 \le \dots \le a_n$. Take
away from $S'$ the poorest player and the largest item of every block, and
repeat this as long as the value of $M(\cdot)$ stays $M$ and there are at
least two players. Say this is done $k$ times, and let $S''$ be what is left.
It is tight by (a), its smallest total is $a_{k+1}$, and its blocks have lost
their $k$ largest items.

First, $a_{k+1} \le z_1 + b_1$. This is clear for $k = 0$, since $z_1 + b_1$
is one of the $a_i$. Let $k \ge 1$ and suppose that $a_{k+1} > z_1 + b_1$.
After its first block $S^-$ has the totals $a_1, \dots, a_n$ without
$z_1 + b_1$, and its other blocks have lost their largest item. If the poorest
player and the largest items are taken away $k - 1$ more times, $S''$ is left.
So $M(S'') \le M(S^-) < M$, by (a) and since $S$ is tight; this is a
contradiction.

Let $h''$ be the sum of the largest items of the blocks of $S''$. Then
$M \le a_{k+1} + h''$, by (a) if $S''$ has two or more players, and trivially if
it has one. Each of the $k$ players taken away has a total
$a_i \ge z_1 + b_n$, and the items taken away with this player add up to at
least $h''$. Together this is at least
\[
  z_1 + b_n + h'' \;\ge\; a_{k+1} - (b_1 - b_n) + h'' \;\ge\; M - \Delta .
\]
By the induction hypothesis $\Sigma(S'') \ge (n-k)M - (n-k-1)\Delta$. Hence
$\Sigma(S) \ge nM - (n-k-1)\Delta - k\Delta = nM - (n-1)\Delta$.
\end{proof}

If all numbers are multiplied by $-1$, BF becomes BF again. So the lemma has a
mirror image. Let $m(S)$ be the smallest total at the end, let $S^+$ be what
is left of $S$ when the richest player is taken away and with this player the
smallest item of every block, and call $S$ \emph{co-tight} if $n = 1$ or
$m(S^+) > m(S)$. If $z_n$ is the largest total of $S$ and $h$ the sum of the
smallest items of its blocks, then
\begin{enumerate}
\item[(a$'$)] $m(S^+) \ge m(S) \ge \min(m(S^+),\, z_n + h)$ for $n \ge 2$;
\item[(b$'$)] $\Sigma(S) - n\, m(S) \le (n-1)\Delta$ if $S$ is co-tight.
\end{enumerate}

\subsection{Proof of Theorem \ref{thm:orders}}

By Theorem \ref{thm:main} the largest total of LPT is at most that of BF, and
the smallest at least that of BF. So let $y$ be the totals of BF, and complete
the last block with zeros. Let $\lambda_j$ and $\mu_j$ be the largest and the
smallest item of block $j$ and $\Delta_j = \lambda_j - \mu_j$ its spread. Then
$\lambda_1 \ge \mu_1 \ge \lambda_2 \ge \mu_2 \ge \dots \ge 0$, and
\begin{equation}\label{eq:telescope}
  \sum_{j \ge s,\; j \ne r} \Delta_j \;\le\; \lambda_s - \Delta_r
  \qquad (s \le r) ,
\end{equation}
because $\mu_j \ge \lambda_{j+1}$: the terms with $j < r$ add up to at most
$\lambda_s - \lambda_r$, and those with $j > r$ to at most $\mu_r$.

Both inequalities are proved by induction on $n$. For $n = 1$ they are
equalities, and both constants increase with $n$. Let $n \ge 2$.

\paragraph{The largest total.} Let $M = \max y_i$, $\rho = \max z_i$ and
$g = M - \rho$. We may assume $g > 0$. Let $S$ be the state after the first
block; its totals are the items of block $1$.

Suppose that $S$ is not tight. Take away the smallest item of block $1$ and
the largest item of every other block. With the remaining items and $n - 1$
players BF's largest total is $M(S^-) = M$. In $z$ let the player who holds
the smallest item of block $1$ exchange the items held in the other blocks for
the largest ones. Nobody else's total goes up. Without this player we have a
round-robin assignment of the remaining items to $n-1$ players in which no
total is larger than $\rho$, and the induction hypothesis gives the claim.

Suppose that $S$ is tight. Lemma \ref{lem:tight}(a) gives
\begin{equation}\label{eq:ghost}
  M \;\le\; \mu_1 + \sum_{j \ge 2} \lambda_j .
\end{equation}
Now let $U$ be the state after two blocks. Take away the poorest player and
the largest item of every block as long as $M(\cdot)$ stays $M$ and there are
at least two players, and let $n' \le n$ players be left. What is left is
tight, so by Lemma \ref{lem:tight}(b) $n'M$ exceeds the sum of its totals and
items by at most $(n'-1)\Delta$, where $\Delta$ is the largest of
$0, \Delta_3, \Delta_4, \dots$. These totals and items are the $n'$ largest of
BF's totals after two blocks and the $n'$ smallest items of each later block.
In $z$ the $n'$ players who are richest after two blocks end up with at least
as much: after two blocks BF's totals are majorized by those of $z$, because
the sum of two vectors is most balanced when they are sorted in opposite
directions \cite{moa}, and in each later block these players get at least its
$n'$ smallest items. So the sum is at most $n'\rho$, and
\begin{equation}\label{eq:gain}
  g \;\le\; \Bigl(1 - \frac{1}{n'}\Bigr)\Delta
    \;\le\; \frac{n-1}{n}\, \Delta .
\end{equation}
Since $g > 0$, $\Delta = \Delta_r$ for some $r \ge 3$. The player who gets the
largest item of block $r$ in $z$ shows that
\begin{equation}\label{eq:one-player}
  \rho \;\ge\; \lambda_r + \sum_{j \ne r} \mu_j .
\end{equation}
Subtract this from \eqref{eq:ghost} and use \eqref{eq:telescope} with $s = 2$:
it follows that $g \le \lambda_2 - \Delta_r$. Since
$\mu_1 \ge \lambda_2 \ge g + \Delta_r$ and
$\mu_2 \ge \lambda_r \ge \Delta_r$, \eqref{eq:one-player} and \eqref{eq:gain}
give
\[
  \rho \;\ge\; \lambda_r + \mu_1 + \mu_2 \;\ge\; g + 3\Delta_r
  \;\ge\; \Bigl(1 + \frac{3n}{n-1}\Bigr) g \;=\; \frac{4n-1}{n-1}\, g ,
\]
and so $M = \rho + g \le \frac{5n-2}{4n-1}\,\rho$.

\paragraph{The smallest total.} Let $m = \min y_i$, $\rho = \min z_i$ and
$g = \rho - m > 0$. BF's totals after two blocks are the sums of the $i$-th
smallest item of one block and the $i$-th largest of the other, so it does not
matter which of the two comes first. Hence $m = m(S) = m(S^*)$, where $S$ has
the items of block $1$ as totals and the blocks $2, 3, 4, \dots$ to come, and
$S^*$ has the items of block $2$ as totals and the blocks $1, 3, 4, \dots$ to
come. If $S$ is not co-tight, take away the largest item of block $1$ and the
smallest item of every other block; if $S^*$ is not co-tight, take away the
largest item of block $2$ and the smallest item of every other block. The
induction hypothesis then gives the claim as before: in $z$ the player who
holds the largest item in question exchanges the other items for the smallest
ones, and nobody else's total goes down.

Suppose that both are co-tight. By (a$'$)
\begin{equation}\label{eq:two-ghosts}
  m \ge \lambda_1 + \sum_{j \ne 1} \mu_j
  \qquad\text{and}\qquad
  m \ge \lambda_2 + \sum_{j \ne 2} \mu_j .
\end{equation}
As before, (b$'$) and the $n'$ players who are poorest in $z$ after two blocks
give $g \le \frac{n-1}{n}\Delta_r$ for some $r \ge 3$. The player who gets the
smallest item of block $r$ in $z$ shows that
$\rho \le \mu_r + \sum_{j \ne r} \lambda_j$. Let $Q$ be the sum of the
$\Delta_j$ with $j \ge 3$ and $j \ne r$. Then \eqref{eq:two-ghosts} gives
$g \le \Delta_2 + Q$ and $g \le \Delta_1 + Q$, and $Q \le \lambda_3 - \Delta_r$
by \eqref{eq:telescope}. Hence
\begin{align*}
  m &\ge \lambda_1 + \mu_2 = \Delta_1 + \mu_1 + \mu_2
     \ge \Delta_1 + \lambda_2 + \mu_2 = \Delta_1 + \Delta_2 + 2\mu_2 \\
    &\ge 2(g - Q) + 2\lambda_3 \ge 2g + 2\Delta_r
     \ge \Bigl(2 + \frac{2n}{n-1}\Bigr) g = \frac{4n-2}{n-1}\, g ,
\end{align*}
and so $\rho = m + g \le \frac{5n-3}{4n-2}\, m$.

\paragraph{The constants.} Let the first two blocks be
$3n-2, \dots, 2n-1$ and $2n-1, \dots, n$. After them all totals of LPT and of
BF are $4n - 2$. If the third block is $n, 0, \dots, 0$, both rules end with
the largest total $5n - 2$. But everybody can have $4n - 1$: the player with
$2n-1$ from the first block takes $n$ and $n$, and a player with $x > 2n-1$
takes $4n-1-x$ and $0$. If the third block is $n, \dots, n, 0$, both rules end
with the smallest total $4n-2$. But everybody can have $5n-3$: the player with
$3n-2$ from the first block takes $2n-1$ and $0$, and a player with $x < 3n-2$
takes $4n-3-x$ and $n$. \qed

\medskip
The smallest total is at most the $n$-th part of the sum. So the second
inequality also bounds $S_{n-1}$, the sum of all totals but the smallest:
$S_{n-1}(y) \le \frac{5n-2}{5n-3}\, S_{n-1}(z)$, with equality in the last
example. For $n \le 3$ the best constant is therefore known for every $S_k$.

\section{Questions}

\begin{enumerate}
\item Between Theorems \ref{thm:power} and \ref{thm:false} there is a gap. Is
  the ratio of \S\ref{sec:diaz} unbounded for $e^{-1/(1-x)}$, as the table
  suggests, and is it bounded for any profile whose differences decay faster
  than every power?
\item By how much can a justified rule beat LPT? The examples of
  \S\ref{sec:class} show that it can, and that there need not be a best one.
\item What is the best constant for the sum $S_k$ of the $k$ largest totals in
  Theorem \ref{thm:orders} if $2 \le k \le n-2$? If $k$ divides $n$, then $k$
  copies of the first example there, for $n/k$ players each, show that it is at
  least $(5n-2k)/(4n-k)$.
\item Is there an analogue of Theorem \ref{thm:main} for machines of different
  speeds, or for players who rank the items alike but value them differently?
\end{enumerate}

\section{What has been checked, and how}\label{sec:checks}

\paragraph{By Lean.} All theorems of this paper, its proposition and its
corollaries are checked by Lean 4 against Mathlib; the proofs are in
\texttt{lean.zip} in the Zenodo record \cite{zenodorec}. The file
\texttt{Statements.lean} there states the results under the numbers they have
here. Whoever has read it, and the few definitions it uses, knows what has been
checked. The rules are modelled item by item, as in the introduction, and a
theorem about a rule is about each of its runs, with ties broken in any way.
Theorem \ref{thm:main}, for example, reads: for every $n$, every sequence of
non-negative reals in which no item exceeds an item of an earlier block, every
run of LPT, every run of BF and every number of items, the two vectors of
totals have the same sum, and for every set of players there is a set of the
same size whose totals under BF add up to at most the totals of the first set
under LPT. That there are such runs is proved as well. Lemmas \ref{lem:swap}
and \ref{lem:tight} are formalised too, and so is the statement on the same
order in every block at the beginning of \S\ref{sec:orders}. There is no
\texttt{sorry}, no \texttt{axiom} and no \texttt{native\_decide}; the only
axioms used are \texttt{propext}, \texttt{Classical.choice} and
\texttt{Quot.sound}, the standard ones. The numerical examples, the table in
\S\ref{sec:diaz} and the remarks between the theorems are not formalised.

\paragraph{By computer.} \texttt{verify.py} in the same record checks the
statements above, and the main steps of their proofs, on many instances in
exact rational arithmetic; only the table in \S\ref{sec:diaz} uses high-precision
decimals. It also checks that the tests can fail, by running them on
statements that are false. It needs nothing beyond Python and takes less
than a minute on a laptop. This is a safeguard against slips, not part of any
proof.

\section{Earlier versions}

Section \ref{sec:orders} is new in version 13, and so are the Lean proofs of all
theorems but Theorem \ref{thm:main}. Apart from this the text is that of version
12, with a shorter proof of Theorem \ref{thm:power} and a few sentences that
point to what is new.

Versions 1 to 11 of the record \cite{zenodorec} stated Theorem \ref{thm:main},
for non-increasing sequences, as a conjecture. They proved it for up to five
players, for four and five by a computer case analysis, reduced it to a scalar
inequality, and proved that inequality in part. Theorem \ref{thm:main} makes
all of this unnecessary and it is left out; version 11 has it in full, with
the programs. The inequality called Theorem 1 there is Theorem
\ref{thm:one-block}(a) here, and Corollary \ref{cor:one} replaces Proposition
6 there: it assumes less and has the constant $1$ in place of $n/(n-1)$.

The companion note \cite{companion} reduces the conjecture of Diaz to two
finiteness conditions, checks them on a number of profiles, and says that the
three open cases are closed and that the conjecture is not threatened. In
general both remarks are wrong, by Theorem \ref{thm:false}. For the profiles
checked there the conclusion stands, and Theorem \ref{thm:power} replaces the
two conditions.

\section*{Acknowledgement}

The theorems, the proofs, the programs and the write-up were worked out with
Claude (Anthropic).

\end{document}